\documentclass[aps,prl,reprint,superscriptaddress,longbibliography,floatfix,nobibnotes]{revtex4-2}

\usepackage[T1]{fontenc}
\usepackage{amsmath,amssymb,bm}
\usepackage{graphicx}
\usepackage{microtype}
\usepackage{xcolor}
\usepackage[colorlinks=true,linkcolor=blue,citecolor=blue,urlcolor=blue]{hyperref}

\graphicspath{{./}}
\newcommand{\Tr}{\operatorname{Tr}}
\newcommand{\bk}{\mathbf{k}}
\newcommand{\bq}{\mathbf{q}}

\begin{document}

\title{Dephasing Records Quantum Distance}
\author{Yu-Hao Wan}
\email[Corresponding author: ]{wanyh@stu.pku.edu.cn}
\affiliation{International Center for Quantum Materials, School of Physics, Peking University, Beijing 100871, China}

\author{Qing-Feng Sun}
\email[Corresponding author: ]{sunqf@pku.edu.cn}
\affiliation{International Center for Quantum Materials, School of Physics, Peking University, Beijing 100871, China}
\affiliation{Hefei National Laboratory, Hefei 230088, China}

\begin{abstract}
Dephasing is commonly thought to erase quantum information as electronic transport becomes classical.
Here we show that in a narrow-band system, dephasing instead converts the quantum geometry of Bloch wave functions into the connectivity of a classical resistor network.
At long wavelengths, the network response is governed by the averaged quantum metric, so that isospectral bands with different metrics exhibit distinct multiterminal resistances.
At short wavelengths, the network encodes the averaged quantum distance at arbitrary momentum transfer, which governs the spatial profile of two-point resistances across the lattice and can be reconstructed from them across the entire Brillouin zone.
Two bands with identical spectra and identical quantum metrics thus yield the same macroscopic Hall-bar resistances but markedly different two-point resistances.
Our results show that quantum geometry survives dephasing and manifests directly in classical resistances.
\end{abstract}
\maketitle

Dephasing is commonly associated with the loss of quantum interference and the emergence of classical transport~\cite{Buttiker1986dephasing,DAmato1990}. In real devices, inelastic scattering suppresses phase coherence, and the electrical response of a quantum conductor becomes Ohmic. The information encoded in the underlying wave functions then appears to be washed out.

Yet beyond the energy dispersion, Bloch wave functions possess an intrinsic geometric structure encoded in their overlaps across momentum space~\cite{Provost1980,Torma2023,Verma2026}, characterized at infinitesimal separation by the quantum metric and at finite momentum separation by the quantum distance~\cite{Marzari1997,Rhim2020}.
In narrow- and flat-band systems where conventional band velocity vanishes, this wave-function geometry becomes essential: the quantum metric governs macroscopic responses ranging from flat-band superfluid stiffness~\cite{Peotta2015,Tian2023,Tanaka2025,Banerjee2025,ChenLaw2024} to anomalous linear and nonlinear conductivities~\cite{Bouzerar2021,Mitscherling2022,Huhtinen2023,Komissarov2024,Gao2023,Wang2023,Kaplan2024,Chau2026,Guo2026} and optical transitions~\cite{Ahn2022,Verma2025,Li2026}.
Even richer physics is governed by the full quantum distance at finite momentum transfer, which controls anomalous flat-band Landau levels~\cite{Rhim2020,Hwang2021}, Landau--Zener tunneling in singular flat bands~\cite{Long2026}, the static structure factor and density correlations of the band~\cite{Souza2000,Onishi2024,Onishi2024PRL}, and the real-space profile of Wannier states beyond their mean-square spread~\cite{Marzari1997,Marzari2012,Lee2026}.
Because both the quantum metric and the quantum distance are fundamentally wave-function properties---motivating recent spectroscopic efforts to measure them~\cite{Tan2019,Gianfrate2020,Kang2025,Kim2025}---a basic question arises: once dephasing destroys phase coherence and renders electronic transport classical, does this quantum-geometric information survive, and in what form?

In this Letter, we show that in a narrow-band system, dephasing converts the quantum geometry of Bloch wave functions into a classical resistor network.
At long wavelengths, the network response is governed by the Brillouin-zone-averaged quantum metric, which determines the macroscopic multiterminal resistances.
At short wavelengths, 
the network encodes the quantum distance at arbitrary momentum transfer: 
this distance governs the spatial dependence of two-point resistances across the lattice and can be reconstructed from them across the entire Brillouin zone.
Consequently, two bands with identical spectra and identical quantum metrics---which are indistinguishable in macroscopic Hall-bar measurements---exhibit markedly different two-point resistances.
Our results show that dephasing records the quantum geometry of a band, from the quantum metric to the quantum distance, in a classical resistor network.

\begin{figure}[!tbp]
  \centering
  \includegraphics[width=\columnwidth]{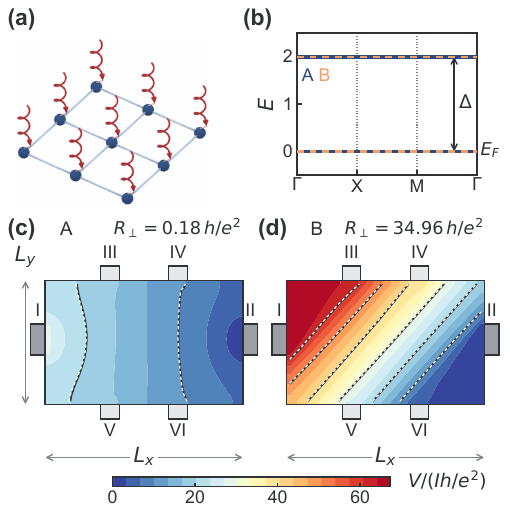}
  \caption{Isospectral six-terminal transport for two zero-Chern-number models.
  (a) Each unit cell couples to a dephasing reservoir (red spiral line).
  (b) Spectrum of Eq.~\eqref{eq:flat-model} along $\Gamma\!\to\!X\!\to\!M\!\to\!\Gamma$ for A (blue solid) and B (orange dashed).
  (c),(d) Voltage maps for A and B in an $L_x\times L_y=32a\times20a$ device (lattice constant $a$), on a common scale: NEGF (colors and black contours) and the network of Eq.~\eqref{eq:projector-network} (white dashed contours).
  Current flows from terminal I to terminal II with $V_{\mathrm{II}}=0$; all other terminals and internal probes float.
  Labels give $R_\perp=(V_{\mathrm{III}}-V_{\mathrm V})/I$.
  Parameters: $\gamma=0.25$, $\Delta=2$, and $E_F=0$.}
  \label{fig:transport}
\end{figure}

\textit{Isospectral transport contrast.}---
To isolate the role of quantum geometry, we consider two flat-band Hamiltonians with identical spectra but different Bloch wave functions,
\begin{equation}
H_{A,B}(\mathbf k)=\frac{\Delta}{2}
\left[I+\hat{\mathbf d}_{A,B}(\mathbf k)\cdot\boldsymbol\sigma\right],
\label{eq:flat-model}
\end{equation}
where $\hat{\mathbf d}=\mathbf d/|\mathbf d|$, and
\begin{equation}
\begin{aligned}
\mathbf d(\mathbf k)=\bigl(&
\lambda\sin(k_x+sk_y),\;
\lambda^{-1}\sin k_y,\;\\
&3+\cos(k_x+sk_y)+\cos k_y
\bigr).
\end{aligned}
\label{eq:band-model}
\end{equation}
We choose $(\lambda,s)=(1,0)$ for model A and $(1.8,1)$ for model B.
The former is the flattened Qi-Wu-Zhang model~\cite{Qi2006}, while the latter has a deformed pseudospin texture.
Both models have exactly flat bands at $E=0$ and $E=\Delta$ [Fig.~\ref{fig:transport}(b)] and zero Chern number, but possess different quantum geometries.

We investigate the transport properties of the two models in a six-terminal Hall bar [Figs.~\ref{fig:transport}(c) and (d)], where terminals I and II serve as the current source and drain and terminals III--VI act as voltage probes.
Besides the six terminal leads, we incorporate dephasing via the standard B\"uttiker virtual-lead method~\cite{Buttiker1986dephasing,DAmato1990,xing2008influence} by attaching a virtual lead (local reservoir) with coupling strength $\gamma$ to every unit cell $\mathbf R$ [Fig.~\ref{fig:transport}(a)].
Electrons entering a virtual lead lose phase memory before being reinjected, and imposing zero net current at each virtual lead ($I_{\mathbf R}=0$) preserves charge conservation.
The current at lead $n$---indexing both the six terminals and all virtual leads at cells $\mathbf R$---follows the Landauer--B\"uttiker formula~\cite{buttiker1986fourterminal,buttiker1988absence},
\begin{equation}
I_n=\frac{e^2}{h}\sum_{m\ne n}
\left(T_{mn}V_n-T_{nm}V_m\right),
\label{eq:LB}
\end{equation}
where $T_{nm}=\operatorname{Tr}[\Gamma_n G^r \Gamma_m G^a]$ is the transmission probability from lead $m$ to lead $n$ evaluated at the Fermi energy $E_F$ via the nonequilibrium Green's function (NEGF) method~\cite{Caroli1971}, with $G^r=(G^a)^\dagger$ the retarded Green's function and $\Gamma_{\mathbf R}=\gamma$ for the virtual leads.
We take $\gamma=0.25$, $\Delta=2$, and $E_F=0$.
At this dephasing strength, both systems obey Ohm's law, as verified by the scaling of resistance with device size (see Supplemental Material, Sec.~S1), confirming that dephasing has driven both systems into the classical transport regime.

We first examine the transverse resistance, $R_\perp=(V_{\mathrm{III}}-V_{\mathrm V})/I$, where $I=I_{\mathrm I}=-I_{\mathrm{II}}$ is the source-drain current.
Despite their identical energy spectra, the two models exhibit different responses: $R_\perp=0.18\,h/e^2$ for model A, compared with $34.96\,h/e^2$ for model B.

To visualize this contrast, we examine the spatial voltage distributions obtained from the same Landauer--B\"uttiker equations.
Imposing zero net current at each floating reservoir determines its local voltage $V_{\mathbf R}$, giving the voltage maps in Figs.~\ref{fig:transport}(c) and (d).
While the equipotential contours are nearly vertical in model A, they become strongly tilted in model B, revealing a pronounced transverse voltage gradient.

\textit{Quantum geometry of the electrical network.}---
To understand the microscopic origin of this contrast, we analytically evaluate the transmission $T_{\mathbf R\mathbf R'}$ between the virtual leads at unit cells $\mathbf R'$ and $\mathbf R$ ($\mathbf R\neq\mathbf R'$).
In the isolated narrow-band regime $W\ll\gamma\ll\Delta$, where $W$ is the target-band width, the retarded Green's function at the band energy reduces to $G^r\simeq-2iP/\gamma$, with $P$ the projector onto the target band.
Substituting $G^r_{\mathbf R\mathbf R'}\simeq-2iP_{\mathbf R\mathbf R'}/\gamma$ and $\Gamma_{\mathbf R}=\gamma$ into $T_{\mathbf R\mathbf R'}=\operatorname{Tr}[\Gamma_{\mathbf R}G^r_{\mathbf R\mathbf R'}\Gamma_{\mathbf R'}G^a_{\mathbf R'\mathbf R}]$ yields
\begin{equation}
\begin{aligned}
T_{\mathbf R\mathbf R'}
&\simeq\gamma^2\left(\frac{2}{\gamma}\right)^2
\operatorname{Tr}\!\left[P_{\mathbf R\mathbf R'}P_{\mathbf R'\mathbf R}\right]
\\
&=4\operatorname{Tr}\!\left[P_{\mathbf R\mathbf R'}P_{\mathbf R'\mathbf R}\right],
\quad \mathbf R\neq\mathbf R',
\end{aligned}
\label{eq:projector-network}
\end{equation}
where $P_{\mathbf R\mathbf R'}=N^{-1}\sum_{\mathbf k}e^{i\mathbf k\cdot(\mathbf R-\mathbf R')}P(\mathbf k)$ is the real-space matrix element of the band projector between cells $\mathbf R'$ and $\mathbf R$, with $P(\mathbf k)=|u_{\mathbf k}\rangle\langle u_{\mathbf k}|$~\cite{Avdoshkin2025}, and $\operatorname{Tr}$ traces over the internal orbitals within a unit cell.
Since $P_{\mathbf R'\mathbf R}=P_{\mathbf R\mathbf R'}^\dagger$, the transmissions are symmetric ($T_{\mathbf R\mathbf R'}=T_{\mathbf R'\mathbf R}\ge 0$), and the zero-current condition $I_{\mathbf R}=0$ in Eq.~\eqref{eq:LB} reduces to
\begin{equation}
I_{\mathbf R}=\frac{e^2}{h}\sum_{\mathbf R'\neq\mathbf R}
T_{\mathbf R\mathbf R'}\left(V_{\mathbf R}-V_{\mathbf R'}\right)=0.
\label{eq:kirchhoff}
\end{equation}
This is Kirchhoff's current law for a classical resistor network with a node at each unit cell and link conductances $(e^2/h)T_{\mathbf R\mathbf R'}$.
Crucially, the dephasing rate $\gamma$ cancels out in
Eq.~\eqref{eq:projector-network}: although dephasing renders transport
classical, the link conductances of the resulting network are fixed solely by
the spatial structure of the band projector, and thus record the geometry of
the Bloch states.

\begin{figure}[!tbp]
  \centering
  \includegraphics[width=\columnwidth]{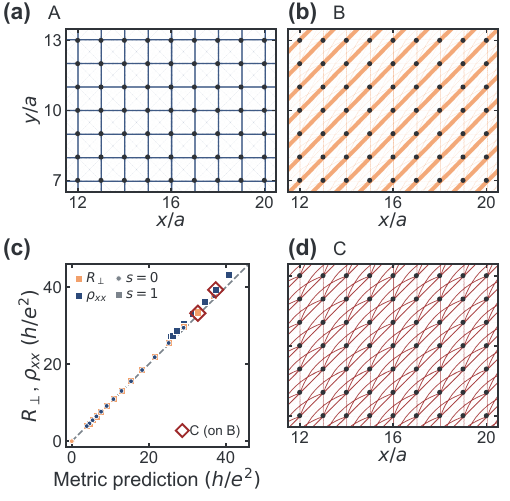}
  \caption{Transmission networks and Hall-bar resistances.
  (a),(b),(d) NEGF transmission networks of models A, B, and C [Eq.~\eqref{eq:band-C}] in a $32\times20$ device; only the central $9\times7$ unit cells are shown.
  Line widths give $(T_{\mathbf R\mathbf R'}+T_{\mathbf R'\mathbf R})/2$; links of length two along $(1,1)$ are drawn as arcs.
  (c) NEGF $R_\perp$ and $\rho_{xx}$ versus their quantum-metric predictions for $\lambda=2^{n/7}$ ($n=-7,\dots,7$) at $s=0$ and $1$, in $128a\times32a$ Hall bars with voltage probes at $x=L_x/3$ and $2L_x/3$; the dashed line marks equality.
  For $s=0$, $R_\perp=0$ for every $\lambda$; the two values of $s$ are shown separately in Fig.~S2 of the Supplemental Material.
  Model C (open diamonds) falls on model B.
  Parameters as in Fig.~\ref{fig:transport}.}
  \label{fig:mechanism}
\end{figure}

Solving Eq.~\eqref{eq:kirchhoff} with Eq.~\eqref{eq:projector-network} reproduces the NEGF equipotentials [white dashed lines in Figs.~\ref{fig:transport}(c) and (d)], confirming that the dephased device behaves as this classical network.
Figures~\ref{fig:mechanism}(a) and (b) show the transmission networks [$(T_{\mathbf R\mathbf R'}+T_{\mathbf R'\mathbf R})/2$], which reveal the origin of this contrast:
isotropic nearest-neighbor links in model A, and dominant links along the $(1,1)$ diagonal in model B.
We characterize their range and anisotropy by the second moment (with $\boldsymbol\delta=(\delta_x, \delta_y)=\mathbf R-\mathbf R'$)
\begin{equation}
K_{ij}=\frac{1}{2}\sum_{\boldsymbol\delta}\delta_i\delta_j T_{\boldsymbol\delta},
\label{eq:network-moment}
\end{equation}
which in the long-wavelength limit is the conductance tensor of the network, with the sheet current density $j_i=-(e^2/h)K_{ij}\partial_jV$ (see Supplemental Material, Sec.~S2).
For a Hall bar with $j_y=0$, this gives $R_\perp=(h/e^2)K_{xy}/\det K$, which vanishes for model A and equals $32.9\,h/e^2$ for model B, close to the NEGF value $34.96\,h/e^2$.

Substituting Eq.~\eqref{eq:projector-network} and Fourier transforming shows that $K_{ij}$ is set by the quantum metric (see Supplemental Material, Sec.~S3),
\begin{equation}
K_{ij}\simeq 2\sum_{\boldsymbol\delta}\delta_i\delta_j
\operatorname{Tr}[P_{\boldsymbol\delta}P_{-\boldsymbol\delta}]
=2\left\langle\operatorname{Tr}[(\partial_iP)(\partial_jP)]\right\rangle_{\mathbf k}
=4\overline g_{ij},
\label{eq:metric-network}
\end{equation}
where $\overline g_{ij}$ is the Brillouin-zone average of $g_{ij}(\mathbf k)$, defined by $\operatorname{Tr}[P(\mathbf k)P(\mathbf k+d\mathbf k)]=1-g_{ij}\,dk_i\,dk_j$~\cite{Provost1980,Marzari1997}.
A faster variation of the Bloch states in momentum space produces longer links in real space, while a $\mathbf k$-independent $P$ yields no links at all.
This result is consistent with the metric-controlled flat-band conductivity obtained from the Kubo formula~\cite{Mitscherling2022}; here the broadening is generated microscopically by dephasing, and the metric emerges as the second moment of the network.
The resulting resistances, $R_\perp=(h/e^2)\,\overline g_{xy}/(4\det\overline g)$ and $\rho_{xx}=(h/e^2)\,\overline g_{yy}/(4\det\overline g)$, agree with NEGF for 30 band geometries [Fig.~\ref{fig:mechanism}(c)].

\textit{Same metric, different networks.}---
The Hall-bar measurements above probe the network only at long wavelengths, where the voltage varies slowly on the lattice scale; they therefore see only the second moment $K_{ij}$ of the link weights, set by the quantum metric.
Two bands with the same metric are thus indistinguishable in such measurements, even if their networks differ.
To demonstrate this, we construct a third band, model C, with the same spectrum, Chern number, and quantum metric as model B.
With $u=k_x+k_y$, model B of Eq.~\eqref{eq:band-model} reads $\mathbf d_B=(\lambda\sin u,\lambda^{-1}\sin k_y,3+\cos u+\cos k_y)$.
Model C replaces the harmonics of $u$ by an equal mixture of first and second harmonics,
\begin{equation}
\begin{aligned}
\mathbf d_C(\mathbf k)=\Bigl(&
\tfrac{\lambda_1}{2}(\sin u+\sin 2u),\;
\lambda_2\sin k_y,\;\\
&3+\tfrac12(\cos u+\cos 2u)+\cos k_y
\Bigr),
\end{aligned}
\label{eq:band-C}
\end{equation}
inserted into Eq.~\eqref{eq:flat-model}, so that model C also has exactly flat bands at $E=0$ and $E=\Delta$ and zero Chern number.
The second harmonic couples next-nearest-neighbor cells along the $(1,1)$ direction, and choosing $(\lambda_1,\lambda_2)=(1.777,0.636)$ makes $\overline g_{ij}$ of model C equal to that of model B.
The two models then give the same Hall-bar resistances [Fig.~\ref{fig:mechanism}(c)]: in $128a\times32a$ Hall bars, $R_\perp=33.46$ and $33.22\,h/e^2$, and $\rho_{xx}=39.35$ and $39.30\,h/e^2$, for B and C, respectively.
Their voltage maps in the device of Fig.~\ref{fig:transport} are also nearly identical (see Supplemental Material, Sec.~S4).
Their networks, however, differ markedly [Figs.~\ref{fig:mechanism}(b) and (d)].
In model B, the links concentrate on nearest neighbors along $(1,1)$.
In model C, the weight is shared between these links and links of length two along the same diagonal, and the total link weight $\sum_{\boldsymbol\delta}T_{\boldsymbol\delta}$ is about half that of model B.
Because a link of length two contributes four times as much to $K_{ij}$ as a nearest-neighbor link, fewer and longer links reproduce the same second moment.

What geometric information is encoded in the full network beyond its second moment?
It is revealed when the potential varies on the range of the links.
Specifically, for a potential modulated at wave vector $\bq$, $V_{\mathbf R}=V_{\bq}e^{i\bq\cdot\mathbf R}$, Kirchhoff's law~\eqref{eq:kirchhoff} yields a linear current response $I_{\bq}=(e^2/h)\mathcal L(\bq)V_{\bq}$, where $(e^2/h)\mathcal L(\bq)$ is the mode conductance of the network at wave vector $\bq$.
Substituting the link weights~\eqref{eq:projector-network} shows that this mode conductance is set directly by the momentum-space overlap of Bloch states shifted by $\bq$ (see Supplemental Material, Sec.~S3),
\begin{equation}
\begin{aligned}
\mathcal L(\bq)
&=\sum_{\boldsymbol\delta}T_{\boldsymbol\delta}\left(1-\cos\bq\cdot\boldsymbol\delta\right)\\
&\simeq 4\left(1-\left\langle\Tr\!\left[P(\bk)P(\bk+\bq)\right]\right\rangle_{\bk}\right)\\
&\equiv 4D(\bq),
\end{aligned}
\label{eq:laplacian-distance}
\end{equation}
where $D(\bq)$ is the Brillouin-zone-averaged quantum distance~\cite{Marzari1997,Rhim2020}, which also determines the cell-resolved static structure factor of the fully occupied band~\cite{Souza2000,Onishi2024,Onishi2024PRL}.
As $\bq\to\mathbf 0$, $D(\bq)=\overline g_{ij}q_iq_j+O(q^4)$, recovering $\mathcal L(\bq)\simeq K_{ij}q_iq_j=4\overline g_{ij}q_iq_j$ from Eq.~\eqref{eq:metric-network}.
Thus, while long-wavelength transport reflects only the quantum metric, the finite-$\bq$ mode conductance $\mathcal L(\bq)$ directly encodes the quantum distance $D(\bq)$ of the full network.
Although models B and C share the same metric and coincide as $\bq\to\mathbf 0$, their distinct networks cause $D(\bq)$ to diverge at shorter wavelengths (finite $\bq$).

\begin{figure}[!tbp]
  \centering
  \includegraphics[width=\columnwidth]{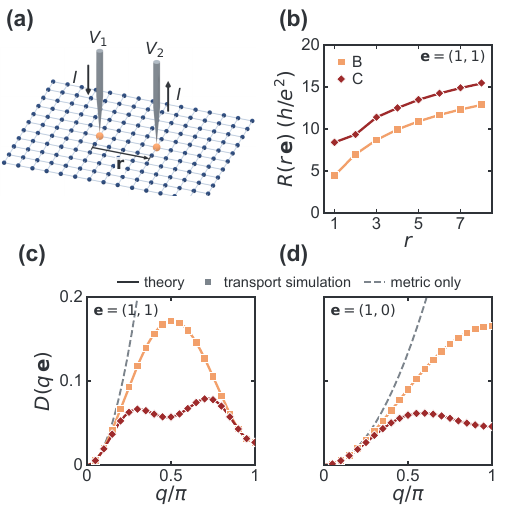}
  \caption{Quantum distance from two-point resistances.
  (a) Two-point measurement: current $I$ is injected and extracted through two local probes separated by $\mathbf r$.
  (b) Two-point resistance $R(r\mathbf e)$ of models B and C along $\mathbf e=(1,1)$: NEGF in an $80a\times80a$ device (symbols) and Eq.~\eqref{eq:two-point-R} (lines).
  (c),(d) $D(q\mathbf e)$ of models B and C along (c) $\mathbf e=(1,1)$ and (d) $\mathbf e=(1,0)$: computed from the band projector (theory, lines), reconstructed via Eq.~\eqref{eq:inverse-distance} from the NEGF two-point resistance map of an $80a\times80a$ lattice (two-point transport, symbols), and the metric-only approximation $\overline g_{ij}e_ie_jq^2$, common to B and C (dashed lines).
  Parameters are as in Fig.~\ref{fig:transport}.}
  \label{fig:distance}
\end{figure}

Measuring $D(\bq)$ in transport thus amounts to measuring $\mathcal L(\bq)$.
Rather than imposing a spatially modulated potential $V_{\bq}e^{i\bq\cdot\mathbf R}$ directly, one can use a point current source, which excites all wave vectors $\bq$ at once; a local two-point resistance measurement then accesses $\mathcal L(\bq)$ and hence $D(\bq)$.
As illustrated in Fig.~\ref{fig:distance}(a), we inject and extract a current $I$ through two local probes separated by $\mathbf r$.
From the Fourier solution of Kirchhoff's equation~\eqref{eq:kirchhoff}~\cite{Cserti2000,Wu2004} (see Supplemental Material, Sec.~S3), the resulting two-point resistance $R(\mathbf r)=(V_1-V_2)/I$ is
\begin{equation}
R(\mathbf r)
=\frac{2h}{e^2}\left\langle\frac{1-\cos\bq\cdot\mathbf r}{\mathcal L(\bq)}\right\rangle_{\bq}
\simeq\frac{h}{2e^2}\left\langle\frac{1-\cos\bq\cdot\mathbf r}{D(\bq)}\right\rangle_{\bq}.
\label{eq:two-point-R}
\end{equation}
The separation and orientation of $\mathbf r$ set the weight $1-\cos(\bq\cdot\mathbf r)$ of each wave vector, so varying the electrode displacement probes different combinations of $D(\bq)$ across the Brillouin zone.

To test Eq.~\eqref{eq:two-point-R}, which is derived from the classical network, against the full dephased quantum system, we consider $80a\times80a$ samples with the same parameters as in Fig.~\ref{fig:transport} and calculate the two-point resistance between two interior cells at separation $\mathbf r=r\mathbf e$ using NEGF, where $r$ is an integer and $\mathbf e$ is a lattice direction.
As shown in Fig.~\ref{fig:distance}(b) for $\mathbf e=(1,1)$, the $D(\bq)$ computed from the bulk Bloch wave functions reproduces the NEGF resistances of both models via Eq.~\eqref{eq:two-point-R}.
At $r=1$, the resistance of model C, $8.41\,h/e^2$, is nearly twice that of model B, $4.46\,h/e^2$, although the two bands share the same quantum metric.
As $r$ increases, the difference between the two resistances approaches a constant offset: their large-$r$ variation is governed by the shared quantum metric, whereas the persistent offset reflects the difference in $D(\bq)$ at finite $\bq$.

\textit{Reconstructing quantum distance.}---
Conversely, spatially resolved two-point resistances determine the quantum distance.
Fourier inversion of Eq.~\eqref{eq:two-point-R} yields
\begin{equation}
D(\bq)\simeq -\frac{h}{2e^2\sum_{\mathbf r}R(\mathbf r)e^{-i\bq\cdot\mathbf r}},
\qquad \bq\neq\mathbf 0.
\label{eq:inverse-distance}
\end{equation}
Applying Eq.~\eqref{eq:inverse-distance} to the two-dimensional NEGF resistance map $R(\mathbf r)$ of an $80a\times80a$ lattice (see Supplemental Material, Sec.~S3 for the numerical procedure) recovers $D(q\mathbf e)$ of both models across the Brillouin zone [symbols in Figs.~\ref{fig:distance}(c) and (d)].
Along $(1,1)$, the reconstruction resolves the single peak of model B near $q=\pi/2$ and the two peaks of model C near $q\approx0.31\pi$ and $0.72\pi$ [Fig.~\ref{fig:distance}(c)].
Along $(1,0)$, $D(q\mathbf e)$ of model B rises up to the zone boundary, while that of model C reaches its maximum near $q\approx0.6\pi$ and then decreases [Fig.~\ref{fig:distance}(d)].
The two models share the same quadratic metric approximation $\overline g_{ij}q_iq_j$ (dashed lines), which holds only at small $q$.
The two-point resistances therefore carry the quantum distance $D(\bq)$ across the entire Brillouin zone and distinguish bands that the quantum metric cannot.

\textit{Conclusions and Discussion.}---
Our results reverse the usual role of dephasing in quantum transport: instead of erasing wave-function information, dephasing converts the quantum geometry of an isolated narrow band into the wiring of a classical resistor network. Identifying the quantum metric as the second moment of this network gives the metric-controlled flat-band conductivity~\cite{Mitscherling2022} a direct real-space origin, while the full network reaches beyond the metric limit. In particular, reconstructing $D(q)$ across the Brillouin zone from two-point resistances provides an all-electrical counterpart to spectroscopic probes of quantum geometry~\cite{Tan2019,Gianfrate2020,Kang2025,Kim2025}. Moreover, because each link conductance equals the intercell density correlation of the filled band, dephasing effectively turns an equilibrium correlation kernel into a transport operator, linking DC resistance measurements directly to the static structure factor and the quantum weight~\cite{Souza2000,Onishi2024,Onishi2024PRL}.

In real materials, dephasing is ubiquitous due to inelastic processes such as
electron-electron and electron-phonon scattering and coupling to environmental
fluctuations. Because the bandwidth $W$ of a flat band is strongly suppressed
while the gap $\Delta$ to remote bands remains sizable, a moderate dephasing
rate can fall into the window $W\ll\gamma\ll\Delta$. Flat-band moir\'e and
rhombohedral graphene systems~\cite{Cao2018,Zhou2021,Tian2023,Mitscherling2022},
which host such isolated narrow bands, therefore provide natural platforms for
exploring this geometric transport regime. In moir\'e systems, the enlarged
superlattice period ($\sim 10$~nm) further brings the unit-cell scale within
reach of local electrical probes, such as scanning tunneling potentiometry with
local current injection or multiprobe STM, which could resolve
$R(\mathbf r)$ and access the quantum distance
$D(\mathbf q)$.

\begin{acknowledgments}
This work was supported by the National Natural Science Foundation of China (Grant Nos.~124B2069 and 12374034), the National Key R\&D Program of China (Grant No.~2024YFA1409002), and the Quantum Science and Technology-National Science and Technology Major Project (Grant No.~2021ZD0302403).
We acknowledge the High-Performance Computing Platform of Peking University for computational resources.
\end{acknowledgments}

\bibliography{references}

\end{document}